\documentclass{svproc}
\usepackage{url}
\usepackage{amsmath, amsfonts, amssymb, graphicx, color}

\begin{document}
\mainmatter              
\title{Multiple Sum/Integral Identities from Decoration Bailey Chains}
\titlerunning{Decoration Bailey Chains}  
%
\author{Mustafa Mullahasanoglu
}
\authorrunning{M. Mullahasanoglu} 
%
\tocauthor{Mustafa Mullahasanoglu}

\institute{Department of Physics, Bogazici University, 34342 Bebek, Istanbul, Türkiye
\\
\email{mustafa.mullahasanoglu@std.bogazici.edu.tr}
}

\maketitle              

\begin{abstract}

A decoration transformation is a four-parameter beta integral that can be read as a composition law for sum/integral operators. We develop an operator framework in which such composition laws generate Bailey chains of multiple sum/integral identities. The framework is realized at the trigonometric, hyperbolic, ordinary, lens hyperbolic and complex gamma levels, with explicit domains of validity. The limits connecting these levels are carried out for the multiple identities themselves. In particular, the trigonometric chains are $q$-deformations of the complex gamma chains. 

\medskip


\end{abstract}
%
\section{Introduction}

Bailey's lemma and its iteration, the Bailey chain, turn one identity between basic hypergeometric series into an infinite family of multiple-sum identities \cite{andrews_askey_roy_1999}. Spiridonov's integral version \cite{spiridonov2004bailey} replaces sequences by functions and the defining matrix by an integral operator. Its key input is an exact evaluation formula, the elliptic beta integral, from which a star-triangle-type relation follows. Integral Bailey lemmas have since been used to organize dualities of supersymmetric gauge theories, whose partition functions are hypergeometric integrals of various types \cite{Brunner:2017lhb,Gahramanov:2015cva,Gahramanov:2022jxz,Catak:2024ygo,Akbulut:2025kow}. They are also tied to the gauge/Yang-Baxter equation correspondence \cite{Spiridonov:2010em,Yamazaki:2012cp}; see the reviews \cite{Yagi:2016oum,Gahramanov:2017ysd,Yamazaki:2018xbx,Gahramanov:2022qge,Mullahasanoglu:2025ont}.

A \emph{decoration transformation}, named after the decoration-iteration transformations of Ising models \cite{Fisher1959}, is an identity that integrates out a vertex joining two edges and produces a single effective edge. For hypergeometric kernels it is a beta integral with four free parameters and no balancing condition \cite{Catak:2024ygo,Catak:2025fye}. Other transformations of Ising-type models, such as the star-square, star-star and flipping relations, have likewise been obtained from supersymmetric dualities \cite{Mullahasanoglu:2023nes,Catak:2021coz,Catak:2025hoz}. In operator form the decoration transformation becomes a composition law $M(s)M(t)=M(s\star t)$. Its iterations reproduce the quiver dualities of \cite{Sacchi:2020pet}; this was shown for elliptic genera, i.e.\ at the level of theta functions, in \cite{Akbulut:2025kow}. The aim here is to place this observation in a general framework and to carry it through the remaining levels of the hierarchy of hypergeometric functions, from trigonometric down to complex gamma functions.

\paragraph{Results.}
\begin{itemize}
\item[(i)] Multiple sum/integral identities at the hyperbolic, ordinary, lens hyperbolic, complex gamma and trigonometric levels (Theorems~\ref{thm:hypchain}, \ref{thm:ordchain}, \ref{thm:lenschain}, \ref{thm:complexchain} and~\ref{thm:trigchain}), with their domains of validity and measures stated explicitly.
\item[(ii)] Limits of the multiple sum/integral identities. After a rescaling of the kernels and the measure, the hyperbolic chains degenerate termwise to the ordinary chains as $\omega_2\to\infty$ (Section~\ref{sec:ord}), and the lens chains to the complex gamma chains as $r\to\infty$ (Proposition~\ref{prop:kernelconv}). The trigonometric chains degenerate to the complex gamma chains as $q\to1$: up to an elementary factor, the gamma function there is a $q$-deformation of the complex gamma function, see \eqref{eq:Gq}, so the trigonometric chains are $q$-deformations of the complex gamma chains (Section~\ref{sec:qlimit}).
\end{itemize}
The limits in (ii), together with the specialization $r=1$, connect the levels as follows:
\begin{equation*}
\begin{array}{ccccc}
\text{trigonometric} & \xrightarrow[\text{\scriptsize Sec.~\ref{sec:qlimit}}]{\;q\to1\;} & \text{complex gamma} & \xleftarrow[\text{\scriptsize Prop.~\ref{prop:kernelconv}}]{\;r\to\infty\;} & \text{lens hyperbolic}\\[6pt]
 & & & & \Big\downarrow{\scriptstyle\,r=1}\\[6pt]
 & & \text{ordinary} & \xleftarrow[\text{\scriptsize Sec.~\ref{sec:ord}}]{\;\omega_2\to\infty\;} & \text{hyperbolic}
\end{array}
\end{equation*}
The beta integrals and the decoration relations at the individual levels are known; the new results are the chain identities for $N\ge3$ and their limits. The physical interpretation of the chains as quiver dualities will be discussed elsewhere.

\section{Operator Framework}\label{sec:framework}

Let $(\Lambda,\star)$ be an abelian group of \emph{spectral parameters}, and let $\mathcal{A}\subset\Lambda$ be a subset; in the examples it consists of the parameters for which the sum/integrals below converge and the contours separate the poles. Let $X$ be a set of positions equipped with an integration functional $F\mapsto\int_X F(z)\,\mathrm{d}\mu(z)$. In all examples $X=\mathcal C\times I$, where $\mathcal C$ is a contour and $I$ is $\{0\}$, $\mathbb{Z}$ or $\mathbb{Z}_r$, and $\int_X$ is a sum over $I$ of integrals over $\mathcal C$.

\begin{definition}[Kernels and sum/integral operators]
A \emph{kernel system} is a family of functions $K_t\colon X\times X\to\mathbb{C}$, $t\in\mathcal{A}$. The associated sum/integral operators are
\begin{equation*}
(M(t)f)(x):=\int_X K_t(x,z)\,f(z)\,\mathrm{d}\mu(z).
\end{equation*}
\end{definition}

Throughout, iterated sum/integrals of products of kernels and of a function $\alpha$ are assumed to converge absolutely, so that the order of summations and integrations may be interchanged.

\begin{definition}[Bailey pair]
Two functions $\alpha(x;t)$, $\beta(x;t)$ form a \emph{Bailey pair with respect to} $t\in\mathcal{A}$ if $\beta(\cdot\,;t)=M(t)\alpha(\cdot\,;t)$.
\end{definition}

\begin{definition}[Decoration relation]
The kernel system satisfies the \emph{decoration relation} if for all $s,t\in\mathcal{A}$ with $s\star t\in\mathcal{A}$ and all $x,w\in X$
\begin{equation}\label{eq:decoration}
\int_X K_s(x,z)\,K_t(z,w)\,\mathrm{d}\mu(z)=K_{s\star t}(x,w),\qquad\text{i.e.}\qquad M(s)M(t)=M(s\star t).
\end{equation}
\end{definition}

\begin{lemma}[Decoration Bailey step]\label{lem:step}
Assume \eqref{eq:decoration}. If $(\alpha,\beta)$ is a Bailey pair with respect to $t$, and $s,s\star t\in\mathcal{A}$, then
\begin{equation*}
\alpha'(x;s\star t):=\alpha(x;t),\qquad \beta'(x;s\star t):=(M(s)\beta(\cdot\,;t))(x)
\end{equation*}
form a Bailey pair with respect to $s\star t$.
\end{lemma}
\begin{proof}
By Fubini and \eqref{eq:decoration}, $\beta'=M(s)M(t)\alpha=M(s\star t)\alpha'$. \qed
\end{proof}

\begin{theorem}[Decoration chain]\label{thm:chain}
Let $N\geq2$ and $t_1,\dots,t_N\in\mathcal{A}$ be such that all partial products $T_k:=t_1\star\cdots\star t_k$, $1\le k\le N$, lie in $\mathcal{A}$. Then for all $z_0,z_N\in X$
\begin{equation}\label{eq:chain}
\int_{X^{N-1}}\prod_{j=1}^{N}K_{t_j}(z_{j-1},z_j)\,\prod_{j=1}^{N-1}\mathrm{d}\mu(z_j)=K_{T_N}(z_0,z_N),
\end{equation}
and the left-hand side does not depend on the order of integration.
\end{theorem}
\begin{proof}
Induction on $N$; the case $N=2$ is \eqref{eq:decoration}. For $N>2$ integrate first over $z_1$. Since $t_1,t_2,T_2\in\mathcal{A}$, the product of the first two kernels becomes $K_{T_2}(z_0,z_2)$. The shorter chain $(T_2,t_3,\dots,t_N)$ has partial products $T_2,\dots,T_N\in\mathcal{A}$, so the induction hypothesis applies. Independence of the order follows from absolute convergence. \qed
\end{proof}

Starting from the Bailey pair $(\alpha,M(t_0)\alpha)$ and iterating Lemma~\ref{lem:step} with $s=t_1,\dots,t_N$, one obtains
\begin{equation*}
\beta_N=M(t_N)\cdots M(t_1)M(t_0)\alpha=M(t_0\star T_N)\alpha,
\end{equation*}
where the second equality is Theorem~\ref{thm:chain} for $(t_0,t_1,\dots,t_N)$, provided all partial products lie in $\mathcal{A}$. Thus \eqref{eq:chain} is the kernel form of the decoration Bailey chain, valid for every $\alpha$.

The decoration relation is the special case $D\equiv1$ of the relation $M(s)D(s\star t)M(t)=D(t)M(s\star t)D(s)$, with multiplication operators $D(t)$, which is the operator form of the star-triangle relation behind the integral Bailey lemma \cite{spiridonov2004bailey}; its realizations by six-parameter beta integrals are discussed in \cite{Gahramanov:2015cva,Gahramanov:2022jxz,Catak:2024ygo}.

If the kernels are rescaled to $a(t)K_t$ and the measure to $\lambda\mu$, the decoration relation is preserved exactly when $\lambda a(s)a(t)=a(s\star t)$. Rescalings of this type appear in the limits of Sections~\ref{sec:hyp}, \ref{sec:lens} and~\ref{sec:trig}, which therefore apply to whole chains.

\section{Hyperbolic Chains and Their Ordinary Limit}\label{sec:hyp}

Let $\omega_1,\omega_2>0$ and $\omega=\omega_1+\omega_2$. For $0<\operatorname{Re} z<\omega$ the hyperbolic gamma function is
\begin{equation}\label{eq:gammaint}
\gamma^{(2)}(z;\omega_1,\omega_2)=\exp\Bigl(-\int_0^\infty\frac{\mathrm{d} x}{x}\Bigl[\frac{\sinh x(2z-\omega)}{2\sinh(x\omega_1)\sinh(x\omega_2)}-\frac{2z-\omega}{2x\omega_1\omega_2}\Bigr]\Bigr),
\end{equation}
and it is continued meromorphically \cite{Ruijsenaars:1997:FOA,BultThesis}. We write $\gamma^{(2)}(z)=\gamma^{(2)}(z;\omega_1,\omega_2)$, $\gamma^{(2)}(a\pm z)=\gamma^{(2)}(a+z)\gamma^{(2)}(a-z)$ and $\gamma^{(2)}(t\pm x\pm w)=\prod_{\epsilon,\delta=\pm1}\gamma^{(2)}(t+\epsilon x+\delta w)$, with independent signs.

\begin{lemma}[\cite{Ruijsenaars:1997:FOA,BultThesis}]\label{lem:hypprop}
The function $\gamma^{(2)}$ satisfies
\begin{gather*}
\textup{(i)}\ \ \gamma^{(2)}(z)\gamma^{(2)}(\omega-z)=1,\qquad
\textup{(ii)}\ \ \gamma^{(2)}(z+\omega_1)=2\sin(\pi z/\omega_2)\,\gamma^{(2)}(z),
\end{gather*}
and (ii) holds also with $\omega_1\leftrightarrow\omega_2$. \textup{(iii)} The poles are at $z\in-\omega_1\mathbb{Z}_{\ge0}-\omega_2\mathbb{Z}_{\ge0}$ and the zeros at $z\in\omega+\omega_1\mathbb{Z}_{\ge0}+\omega_2\mathbb{Z}_{\ge0}$.
\end{lemma}

\begin{theorem}[\cite{Stokman:2005hyp,BultThesis}]\label{thm:hyp}
If $\operatorname{Re} a_j>0$ and $\operatorname{Re}(a_1+a_2+a_3+a_4)<\omega$, then
\begin{equation}\label{eq:hypint}
\int_{\mathrm{i}\mathbb{R}}\frac{\prod_{j=1}^4\gamma^{(2)}(a_j\pm z)}{\gamma^{(2)}(\pm2z)}\frac{\mathrm{d} z}{2\mathrm{i}\sqrt{\omega_1\omega_2}}
=\frac{\prod_{1\le j<k\le4}\gamma^{(2)}(a_j+a_k)}{\gamma^{(2)}(a_1+a_2+a_3+a_4)}.
\end{equation}
\end{theorem}

Identity \eqref{eq:hypint} is the squashed-sphere form of the confining case of Aharony duality \cite{Aharony:1997gp} for 3d $\mathcal N=2$ $SU(2)$ with four doublets. Hyperbolic solutions of the star-square relation were obtained in \cite{Mullahasanoglu:2023nes}.

\begin{definition}[Hyperbolic kernels]
Let $\Lambda=\mathbb{C}$ with $s\star t=s+t$, $\mathcal{A}=\{t:0<\operatorname{Re} t<\omega/2\}$, $X=\mathrm{i}\mathbb{R}$, and
\begin{equation*}
K_t(x,w):=\frac{\gamma^{(2)}(t\pm x\pm w)}{\gamma^{(2)}(2t)},\qquad \int_X F\,\mathrm{d}\mu:=\int_{\mathrm{i}\mathbb{R}}F(z)\frac{\mathrm{d} z}{2\mathrm{i}\sqrt{\omega_1\omega_2}\,\gamma^{(2)}(\pm2z)}.
\end{equation*}
\end{definition}

\begin{proposition}[Hyperbolic decoration, cf.\ \cite{Catak:2025fye}]\label{prop:hypdec}
For $s,t\in\mathcal{A}$ with $\operatorname{Re}(s+t)<\omega/2$ and $x,w\in\mathrm{i}\mathbb{R}$, $\int_XK_s(x,z)K_t(z,w)\,\mathrm{d}\mu(z)=K_{s+t}(x,w)$.
\end{proposition}
\begin{proof}
Take $a=(s\pm x,t\pm w)$ in Theorem~\ref{thm:hyp}: $\operatorname{Re} a_j\in\{\operatorname{Re} s,\operatorname{Re} t\}$ and $\sum a_j=2(s+t)$. The right-hand side of \eqref{eq:hypint} is $\gamma^{(2)}(2s)\gamma^{(2)}(2t)\gamma^{(2)}(s+t\pm x\pm w)/\gamma^{(2)}(2s+2t)$. \qed
\end{proof}

\begin{theorem}[Hyperbolic chain]\label{thm:hypchain}
Let $N\ge2$, $\operatorname{Re} t_j>0$ and $\operatorname{Re}T<\omega/2$, where $T=t_1+\dots+t_N$. Then for $z_0,z_N\in\mathrm{i}\mathbb{R}$
\begin{multline*}
\int_{(\mathrm{i}\mathbb{R})^{N-1}}\prod_{j=1}^N\frac{\gamma^{(2)}(t_j\pm z_{j-1}\pm z_j)}{\gamma^{(2)}(2t_j)}\prod_{j=1}^{N-1}\frac{\mathrm{d} z_j}{2\mathrm{i}\sqrt{\omega_1\omega_2}\,\gamma^{(2)}(\pm2z_j)}\\
=\frac{\gamma^{(2)}(T\pm z_0\pm z_N)}{\gamma^{(2)}(2T)}.
\end{multline*}
\end{theorem}
\begin{proof}
The partial sums satisfy $0<\operatorname{Re} T_k\le\operatorname{Re} T<\omega/2$. Thus the claim follows from Proposition~\ref{prop:hypdec} and Theorem~\ref{thm:chain}. \qed
\end{proof}

\subsection{Ordinary Chains}\label{sec:ord}

\begin{lemma}[cf.\ \cite{Ruijsenaars:1997:FOA,Sarkissian:2020ipg,Mullahasanoglu:2024stv}]\label{lem:classasym}
For fixed $\omega_1>0$ and $z\notin-\omega_1\mathbb{Z}_{\ge0}$, locally uniformly in $z$,
\begin{equation*}
\gamma^{(2)}(z;\omega_1,\omega_2)=\frac{\Gamma(z/\omega_1)}{\sqrt{2\pi}}\Bigl(\frac{\omega_2}{2\pi\omega_1}\Bigr)^{\frac12-\frac{z}{\omega_1}}\bigl(1+o(1)\bigr),\qquad\omega_2\to+\infty.
\end{equation*}
\end{lemma}

\begin{lemma}[Uniform cancellation of prefactors]\label{lem:prefactor}
Let $P(x)=CL^{\kappa-x}$ with constants $C\neq0$, $L>0$, $\kappa\in\mathbb{C}$. For all $a_1,\dots,a_4,z\in\mathbb{C}$,
\begin{equation*}
\frac{\prod_{j<k}P(a_j+a_k)}{P(a_1+a_2+a_3+a_4)}=C^{-1}L^{-\kappa}\,\frac{\prod_{j=1}^4P(a_j+z)P(a_j-z)}{P(2z)P(-2z)}.
\end{equation*}
\end{lemma}
\begin{proof}
The left-hand side equals $C^5L^{5\kappa-2\sum_j a_j}$, and the fraction on the right equals $C^6L^{6\kappa-2\sum_j a_j}$. \qed
\end{proof}

The factor relating the two sides depends neither on $z$ nor on $a_j$, so in a beta integral the prefactors produced by a degeneration only rescale the measure.

\begin{proposition}[de Branges-Wilson integral \cite{deBranges:1972,Wilson:1980}]\label{prop:dBW}
If $\operatorname{Re} a_j>0$, then
\begin{equation}\label{eq:dBW}
\int_{\mathrm{i}\mathbb{R}}\frac{\prod_{j=1}^4\Gamma(a_j\pm z)}{\Gamma(\pm2z)}\frac{\mathrm{d} z}{4\pi\mathrm{i}}=\frac{\prod_{1\le j<k\le4}\Gamma(a_j+a_k)}{\Gamma(a_1+a_2+a_3+a_4)}.
\end{equation}
\end{proposition}

Identity \eqref{eq:dBW} is the limit $\omega_2\to\infty$ of \eqref{eq:hypint} after $z\to\omega_1z$, $a_j\to\omega_1a_j$, cf.\ \cite{Mullahasanoglu:2024stv}.

\begin{definition}[Ordinary kernels]
Let $\Lambda=\mathbb{C}$ with $s\star t=s+t$, $\mathcal{A}=\{t:\operatorname{Re} t>0\}$, $X=\mathrm{i}\mathbb{R}$, and
\begin{equation*}
K^{\rm ord}_t(x,w):=\frac{\Gamma(t\pm x\pm w)}{\Gamma(2t)},\qquad \int_XF\,\mathrm{d}\mu:=\int_{\mathrm{i}\mathbb{R}}\frac{F(z)\,\mathrm{d} z}{4\pi\mathrm{i}\,\Gamma(\pm2z)}.
\end{equation*}
\end{definition}

\begin{proposition}\label{prop:classdec}
The ordinary kernels satisfy \eqref{eq:decoration} for all $s,t$ with $\operatorname{Re} s,\operatorname{Re} t>0$.
\end{proposition}
\begin{proof}
Apply Proposition~\ref{prop:dBW} with $a=(s\pm x,t\pm w)$ as in Proposition~\ref{prop:hypdec}. \qed
\end{proof}

\begin{theorem}[Ordinary chain]\label{thm:ordchain}
Let $N\ge2$ and $\operatorname{Re} t_j>0$, and put $T=t_1+\dots+t_N$. Then for $z_0,z_N\in\mathrm{i}\mathbb{R}$
\begin{equation*}
\int_{(\mathrm{i}\mathbb{R})^{N-1}}\prod_{j=1}^N\frac{\Gamma(t_j\pm z_{j-1}\pm z_j)}{\Gamma(2t_j)}\prod_{j=1}^{N-1}\frac{\mathrm{d} z_j}{4\pi\mathrm{i}\,\Gamma(\pm2z_j)}
=\frac{\Gamma(T\pm z_0\pm z_N)}{\Gamma(2T)}.
\end{equation*}
There is no upper bound on $\operatorname{Re} T$.
\end{theorem}
\begin{proof}
Here $\mathcal{A}$ is closed under $\star$, so Theorem~\ref{thm:chain} applies to every chain, with Proposition~\ref{prop:classdec}. \qed
\end{proof}

After $t_j\to\omega_1t_j$ and $z_j\to\omega_1z_j$, Lemmas~\ref{lem:classasym} and~\ref{lem:prefactor} show that the prefactors produced in the limit $\omega_2\to\infty$ only rescale the kernels and the measure, so Theorem~\ref{thm:ordchain} is the termwise limit of Theorem~\ref{thm:hypchain}.

\section{Lens Hyperbolic and Complex Gamma Chains}\label{sec:lens}

\subsection{The Lens Hyperbolic Gamma Function}

\begin{definition}
Let $\omega_1,\omega_2>0$ and $\omega=\omega_1+\omega_2$ as in Section~\ref{sec:hyp}. For $r\in\mathbb{Z}_{>0}$, $x\in\mathbb{C}$ and $n\in\mathbb{Z}$ set
\begin{equation*}
\gamma_h(x,n):=\gamma^{(2)}(x+\omega_1n;\omega_1r,\omega)\,\gamma^{(2)}(x+\omega_2(r-n);\omega_2r,\omega).
\end{equation*}
We write $\gamma_h(a\pm z,u\pm y)=\gamma_h(a+z,u+y)\gamma_h(a-z,u-y)$, $\gamma_h(\pm2z,\pm2y)=\gamma_h(2z,2y)\gamma_h(-2z,-2y)$ and $\gamma_h(t\pm x\pm w,p\pm m\pm k)=\prod_{\epsilon,\delta=\pm1}\gamma_h(t+\epsilon x+\delta w,p+\epsilon m+\delta k)$.
\end{definition}

The function $\gamma_h$ is the lens hyperbolic gamma function entering partition functions on the squashed lens space $S^3_b/\mathbb{Z}_r$ \cite{Benini:2011nc,Gahramanov:2016ilb,Bozkurt:2020gyy,Gahramanov:2022jxz}, written with real periods, so that the natural contour is $\mathrm{i}\mathbb{R}$. Lens versions of the gauge/YBE correspondence at the elliptic level were developed in \cite{Yamazaki:2013nra,Kels:2017toi,Kels:2017vbc}.

\begin{lemma}\label{lem:grprop}
\textup{(i)} For $r=1$, $\gamma_h(x,0)=\gamma^{(2)}(x;\omega_1,\omega_2)$. Moreover,
\begin{gather*}
\textup{(ii)}\ \ \gamma_h(x,n+r)=(-1)^n\gamma_h(x,n),\qquad
\textup{(iii)}\ \ \gamma_h(x,n)\,\gamma_h(\omega-x,-n)=(-1)^n.
\end{gather*}
\textup{(iv)} For every $n\in\mathbb{Z}$, $x\mapsto\gamma_h(x,n)$ is holomorphic in $\operatorname{Re} x>0$ and has no zeros in $\operatorname{Re} x<\omega$.
\end{lemma}
\begin{proof}
Properties (ii)-(iv) follow by applying Lemma~\ref{lem:hypprop} to the periods $(\omega_jr,\omega)$, and (i) follows from the integral representation \eqref{eq:gammaint}, cf.\ \cite{Gahramanov:2016ilb,Mullahasanoglu:2024stv}. \qed
\end{proof}

\begin{theorem}[Lens hyperbolic beta integral, cf.\ \cite{Gahramanov:2016ilb,Mullahasanoglu:2024stv,Catak:2025fye}]\label{thm:lens}
Let $r\ge1$, $u_j\in\mathbb{Z}$, $\operatorname{Re} a_j>0$ and $\operatorname{Re}(a_1+a_2+a_3+a_4)<\omega$. Then
\begin{multline}\label{eq:lensint}
\frac1r\sum_{y\in\mathbb{Z}_r}\int_{\mathrm{i}\mathbb{R}}\frac{\prod_{j=1}^4\gamma_h(a_j\pm z,u_j\pm y)}{\gamma_h(\pm2z,\pm2y)}\frac{\mathrm{d} z}{2\mathrm{i}\sqrt{\omega_1\omega_2}}\\
=\frac{\prod_{1\le j<k\le4}\gamma_h(a_j+a_k,u_j+u_k)}{\gamma_h\bigl(\sum_ja_j,\sum_ju_j\bigr)}.
\end{multline}
\end{theorem}

The summand is $r$-periodic in $y$ by Lemma~\ref{lem:grprop}-(ii), since the signs cancel in pairs. Lemma~\ref{lem:grprop}-(iv) shows that the contour separates the poles. For $r=1$, \eqref{eq:lensint} is Theorem~\ref{thm:hyp} by Lemma~\ref{lem:grprop}-(i). Identity \eqref{eq:lensint} is the four-parameter lens hyperbolic integral, which arises from the six-parameter lens integral of \cite{Gahramanov:2016ilb}.

\begin{definition}[Lens kernels]
Let $\Lambda=\mathbb{C}\times\mathbb{Z}$ with componentwise addition, $\mathcal{A}=\{(t,p):0<\operatorname{Re} t<\omega/2\}$, $X=\mathrm{i}\mathbb{R}\times\mathbb{Z}_r$, and
\begin{gather*}
K^{(r)}_{(t,p)}\bigl((x,m),(w,k)\bigr):=\frac{\gamma_h(t\pm x\pm w,p\pm m\pm k)}{\gamma_h(2t,2p)},\\
\int_XF\,\mathrm{d}\mu_r:=\frac1r\sum_{n\in\mathbb{Z}_r}\int_{\mathrm{i}\mathbb{R}}\frac{F(z,n)\,\mathrm{d} z}{2\mathrm{i}\sqrt{\omega_1\omega_2}\,\gamma_h(\pm2z,\pm2n)}.
\end{gather*}
The kernel is $r$-periodic in $m$ and $k$: under $m\mapsto m+r$ the four discrete arguments change by $\pm r$, and the signs from Lemma~\ref{lem:grprop}-(ii) multiply to $(-1)^{4p-2r}=1$.
\end{definition}

\begin{proposition}[Lens decoration, cf.\ \cite{Catak:2024ygo}]\label{prop:lensdec}
For $(s,p),(t,p')\in\mathcal{A}$ with $\operatorname{Re}(s+t)<\omega/2$, $x,w\in\mathrm{i}\mathbb{R}$ and $m,k\in\mathbb{Z}_r$,
\begin{multline*}
\int_XK^{(r)}_{(s,p)}\bigl((x,m),(z,n)\bigr)\,K^{(r)}_{(t,p')}\bigl((z,n),(w,k)\bigr)\,\mathrm{d}\mu_r(z,n)\\
=K^{(r)}_{(s+t,p+p')}\bigl((x,m),(w,k)\bigr).
\end{multline*}
\end{proposition}
\begin{proof}
Apply Theorem~\ref{thm:lens} with $a=(s\pm x,t\pm w)$ and $u=(p\pm m,p'\pm k)$. \qed
\end{proof}

\begin{theorem}[Lens chain]\label{thm:lenschain}
Let $r\ge1$, $N\ge2$, $\operatorname{Re} t_j>0$, $\operatorname{Re}T<\omega/2$ and $p_j\in\mathbb{Z}$, where $T=t_1+\dots+t_N$; put $P=p_1+\dots+p_N$. Then for $z_0,z_N\in\mathrm{i}\mathbb{R}$ and $n_0,n_N\in\mathbb{Z}$
\begin{multline*}
\frac{1}{r^{N-1}}\sum_{n_1,\dots,n_{N-1}\in\mathbb{Z}_r}\int_{(\mathrm{i}\mathbb{R})^{N-1}}\prod_{j=1}^N\frac{\gamma_h(t_j\pm z_{j-1}\pm z_j,p_j\pm n_{j-1}\pm n_j)}{\gamma_h(2t_j,2p_j)}\\
\times\prod_{j=1}^{N-1}\frac{\mathrm{d} z_j}{2\mathrm{i}\sqrt{\omega_1\omega_2}\,\gamma_h(\pm2z_j,\pm2n_j)}\\
=\frac{\gamma_h(T\pm z_0\pm z_N,P\pm n_0\pm n_N)}{\gamma_h(2T,2P)}.
\end{multline*}
\end{theorem}
\begin{proof}
The partial sums satisfy $0<\operatorname{Re} T_k\le\operatorname{Re} T<\omega/2$, so Proposition~\ref{prop:lensdec} and Theorem~\ref{thm:chain} apply. \qed
\end{proof}

For $r=1$, Theorem~\ref{thm:lenschain} reduces to Theorem~\ref{thm:hypchain}.

\subsection{Complex Gamma Chains}\label{sec:complex}

We use the complex gamma function \cite{Sarkissian:2020ipg,Mullahasanoglu:2024stv} in the form
\begin{equation*}
\boldsymbol{\Gamma}(z,y):=\frac{\Gamma\bigl(\frac{z+y}{2}\bigr)}{\Gamma\bigl(1-\frac{z-y}{2}\bigr)},\qquad z\in\mathbb{C},\ y\in\mathbb{Z},
\end{equation*}
with the shorthands $\boldsymbol{\Gamma}(a\pm z,u\pm y)$, $\boldsymbol{\Gamma}(\pm2z,\pm2y)$ and $\boldsymbol{\Gamma}(t\pm x\pm w,p\pm m\pm k)$ defined as for $\gamma_h$. Thus $\boldsymbol{\Gamma}(\mathrm{i}x,n)=\Gamma(\frac{n+\mathrm{i}x}{2})/\Gamma(1+\frac{n-\mathrm{i}x}{2})$ is the function used, with $x\in\mathbb{R}$, in \cite{Kels:2013ola,Kels:2015bda,Eren:2019ibl,Sarkissian:2020ipg}.

\begin{theorem}[Complex beta integral \cite{Derkachov:2020sigma,Sarkissian:2020ipg}]\label{thm:complex}
Let $u_j\in\mathbb{Z}$, $\operatorname{Re} a_j>0$ and $\operatorname{Re}(a_1+a_2+a_3+a_4)<2$. Then
\begin{equation}\label{eq:complexint}
\sum_{y\in\mathbb{Z}}\int_{\mathrm{i}\mathbb{R}}\frac{\prod_{j=1}^4\boldsymbol{\Gamma}(a_j\pm z,u_j\pm y)}{\boldsymbol{\Gamma}(\pm2z,\pm2y)}\frac{\mathrm{d} z}{8\pi\mathrm{i}}
=\frac{\prod_{1\le j<k\le4}\boldsymbol{\Gamma}(a_j+a_k,u_j+u_k)}{\boldsymbol{\Gamma}\bigl(\sum_ja_j,\sum_ju_j\bigr)}.
\end{equation}
\end{theorem}

In two dimensions, \eqref{eq:complexint} is the equality of $S^2$ partition functions of a 2d $\mathcal N=(2,2)$ $SU(2)$ theory with four doublets and of its dual, which is the setting of the two-dimensional version of the gauge/YBE correspondence \cite{Yamazaki:2015voa}.

\begin{definition}[Complex kernels]
Let $\Lambda=\mathbb{C}\times\mathbb{Z}$, $\mathcal{A}=\{(t,p):0<\operatorname{Re} t<1\}$, $X=\mathrm{i}\mathbb{R}\times\mathbb{Z}$, and
\begin{gather*}
K^{\mathbb{C}}_{(t,p)}\bigl((x,m),(w,k)\bigr):=\frac{\boldsymbol{\Gamma}(t\pm x\pm w,p\pm m\pm k)}{\boldsymbol{\Gamma}(2t,2p)},\\
\int_XF\,\mathrm{d}\mu^{\mathbb{C}}:=\sum_{n\in\mathbb{Z}}\int_{\mathrm{i}\mathbb{R}}\frac{F(z,n)\,\mathrm{d} z}{8\pi\mathrm{i}\,\boldsymbol{\Gamma}(\pm2z,\pm2n)}.
\end{gather*}
\end{definition}

\begin{proposition}[Complex decoration, cf.\ \cite{Catak:2025fye}]\label{prop:complexdec}
For $(s,p),(t,p')\in\mathcal{A}$ with $\operatorname{Re}(s+t)<1$, $x,w\in\mathrm{i}\mathbb{R}$ and $m,k\in\mathbb{Z}$,
\begin{multline*}
\sum_{n\in\mathbb{Z}}\int_{\mathrm{i}\mathbb{R}}K^{\mathbb{C}}_{(s,p)}\bigl((x,m),(z,n)\bigr)\,K^{\mathbb{C}}_{(t,p')}\bigl((z,n),(w,k)\bigr)\,\frac{\mathrm{d} z}{8\pi\mathrm{i}\,\boldsymbol{\Gamma}(\pm2z,\pm2n)}\\
=K^{\mathbb{C}}_{(s+t,p+p')}\bigl((x,m),(w,k)\bigr).
\end{multline*}
\end{proposition}
\begin{proof}
Apply Theorem~\ref{thm:complex} with $a=(s\pm x,t\pm w)$ and $u=(p\pm m,p'\pm k)$. Then $\operatorname{Re} a_j\in\{\operatorname{Re} s,\operatorname{Re} t\}$, $\sum a_j=2(s+t)$. \qed
\end{proof}

\begin{theorem}[Complex chain]\label{thm:complexchain}
Let $N\ge2$, $\operatorname{Re} t_j>0$, $\operatorname{Re}T<1$ and $p_j\in\mathbb{Z}$, where $T=t_1+\dots+t_N$; put $P=p_1+\dots+p_N$. Then for $z_0,z_N\in\mathrm{i}\mathbb{R}$ and $n_0,n_N\in\mathbb{Z}$
\begin{multline}\label{eq:complexchain}
\sum_{n_1,\dots,n_{N-1}\in\mathbb{Z}}\int_{(\mathrm{i}\mathbb{R})^{N-1}}\prod_{j=1}^N\frac{\boldsymbol{\Gamma}(t_j\pm z_{j-1}\pm z_j,p_j\pm n_{j-1}\pm n_j)}{\boldsymbol{\Gamma}(2t_j,2p_j)}\\
\times\prod_{j=1}^{N-1}\frac{\mathrm{d} z_j}{8\pi\mathrm{i}\,\boldsymbol{\Gamma}(\pm2z_j,\pm2n_j)}\\
=\frac{\boldsymbol{\Gamma}(T\pm z_0\pm z_N,P\pm n_0\pm n_N)}{\boldsymbol{\Gamma}(2T,2P)}.
\end{multline}
\end{theorem}
\begin{proof}
The partial sums satisfy $0<\operatorname{Re} T_k\le\operatorname{Re} T<1$, so Theorem~\ref{thm:chain} applies with Proposition~\ref{prop:complexdec}. \qed
\end{proof}

In the limit $r\to\infty$, which relates the lens chains to the complex gamma chains, a continuous variable $x$ with discrete partner $n$ is traded for
\begin{equation}\label{eq:redef}
z=\frac{2x+(\omega_1-\omega_2)n}{\omega},
\end{equation}
so that $x+\omega_1n=\omega(z+n)/2$ and $x-\omega_2n=\omega(z-n)/2$. For $\omega_1\neq\omega_2$ the line $x\in\mathrm{i}\mathbb{R}$ becomes the line $\operatorname{Re} z=(\omega_1-\omega_2)n/\omega$, which still separates the pole sequences; on such lines the complex kernels below are understood by meromorphic continuation.
The point $(\omega-x,-n)$ corresponds to $(2-z,-n)$, and the reflection formula of Lemma~\ref{lem:grprop}-(iii) has the exact counterpart $\boldsymbol{\Gamma}(z,n)\,\boldsymbol{\Gamma}(2-z,-n)=(-1)^n$. The next result makes the correspondence quantitative.

\begin{proposition}[Lens asymptotics, cf.\ \cite{Eren:2019ibl,Mullahasanoglu:2024stv}]\label{prop:lensasym}
Let $x$ and $z$ be related by \eqref{eq:redef}, and put
\begin{equation*}
L=\frac{r\sqrt{\omega_1\omega_2}}{2\pi\omega},\qquad\rho=\Bigl(\frac{\omega_2}{\omega_1}\Bigr)^{1/2}.
\end{equation*}
For fixed $n\in\mathbb{Z}$ and $z$ off the poles, locally uniformly in $z$,
\begin{equation*}
\gamma_h(x,n)=\rho^nL^{1-z}\,\boldsymbol{\Gamma}(z,n)\bigl(1+o(1)\bigr),\qquad r\to\infty.
\end{equation*}
\end{proposition}

Theorem~\ref{thm:complex} arises from Theorem~\ref{thm:lens} in the limit $r\to\infty$, cf.\ \cite{Eren:2019ibl,Mullahasanoglu:2024stv,Catak:2025fye}. In this limit the window $(-r/2,r/2]$ of representatives of $\mathbb{Z}_r$ grows to $\mathbb{Z}$, which explains the appearance of a \emph{bilateral} sum, and by Lemma~\ref{lem:prefactor} the prefactors of Proposition~\ref{prop:lensasym} turn the lens measure into $\mathrm{d}z/(8\pi\mathrm{i})$. A complete proof of the interchange of limit and sum/integral requires uniform bounds, which we do not discuss.

\begin{proposition}[Convergence of lens kernels]\label{prop:kernelconv}
Let $L$ and $\rho$ be as in Proposition~\ref{prop:lensasym}, and let $\tau$, $\xi$, $\eta$ and $\zeta$ correspond to $t$, $x$, $w$ and $z$ by \eqref{eq:redef}, with the discrete partners $p$, $m$, $k$ and $n$. Fix $(x,m)$, $(w,k)$ and $(z,n)$ in $\mathrm{i}\mathbb{R}\times\mathbb{Z}$. As $r\to\infty$,
\begin{gather*}
L^{2\tau-3}\rho^{-2p}K^{(r)}_{(t,p)}\bigl((x,m),(w,k)\bigr)\longrightarrow K^{\mathbb{C}}_{(\tau,p)}\bigl((\xi,m),(\eta,k)\bigr),\\
L^3\,\frac{\omega}{4\mathrm{i}r\sqrt{\omega_1\omega_2}\,\gamma_h(\pm2z,\pm2n)}\longrightarrow\frac{1}{8\pi\mathrm{i}\,\boldsymbol{\Gamma}(\pm2\zeta,\pm2n)},
\end{gather*}
where the left-hand side of the second line is the density of $L^3\mathrm{d}\mu_r$ with respect to $\mathrm{d}\zeta$. The rescaled lens kernels satisfy the decoration relation with respect to the rescaled measure for every $r$, and they converge termwise to the complex kernels.
\end{proposition}
\begin{proof}
Since \eqref{eq:redef} is affine, Proposition~\ref{prop:lensasym} shows that the four factors of the kernel contribute $\rho^{4p}L^{4-4\tau}$ and the denominator $\rho^{2p}L^{1-2\tau}$. In the same way, since the powers of $\rho$ cancel,
\begin{equation*}
\gamma_h(\pm2z,\pm2n)\sim L^2\,\boldsymbol{\Gamma}(\pm2\zeta,\pm2n),\qquad\frac{\omega}{4\mathrm{i}r\sqrt{\omega_1\omega_2}}=\frac{L^{-1}}{8\pi\mathrm{i}},
\end{equation*}
and $\mathrm{d} z=\frac{\omega}{2}\mathrm{d}\zeta$, which gives the second line. Finally, $L^3a(s,p)\,a(t,p')=a(s+t,p+p')$ for $a(t,p)=L^{2\tau-3}\rho^{-2p}$, because $\tau$ is additive, and this gives the decoration relation. \qed
\end{proof}

\section{Trigonometric Chains and Their Complex Gamma Limit}\label{sec:trig}

Let $0<|q|<1$, fix a branch of $q^{1/2}$ and set, for $a,z\in\mathbb{C}^\times$ and $m,n\in\mathbb{Z}$,
\begin{gather*}
\Gamma_q(a;m):=\frac{(q^{1+m/2}a^{-1};q)_\infty}{(q^{m/2}a;q)_\infty},\\
\Gamma_q(a,n;z,m):=\frac{\Gamma_q(az;n+m)\,\Gamma_q(az^{-1};n-m)}{a^nz^m}.
\end{gather*}
The second function is the one used in \cite{Gahramanov:2015cva}. Here $\Gamma_q$ denotes the trigonometric gamma function; it should not be confused with Jackson's $q$-gamma function, which is denoted $\Gamma^{\rm J}_q$ in Section~\ref{sec:qlimit}. We also write
\begin{equation*}
\Gamma_q(tx^{\pm1},p\pm m;w,k)=\Gamma_q(tx,p+m;w,k)\,\Gamma_q(tx^{-1},p-m;w,k).
\end{equation*}

\begin{theorem}[\cite{Gahramanov:2016wxi}]\label{thm:trig}
Let $u_j\in\mathbb{Z}$, $|a_j|<1$ and $|q|<|a_1a_2a_3a_4|$. Then
\begin{multline*}
\sum_{y\in\mathbb{Z}}\oint_{\mathbb{T}}\prod_{j=1}^4\Gamma_q(a_j,u_j;z,y)\,\frac{\mathrm{d} z}{4\pi\mathrm{i}z\,\Gamma_q(1,0;z^2,2y)}\\
=\frac{\prod_{1\le j<k\le4}\Gamma_q(a_ja_k;u_j+u_k)}{\Gamma_q(a_1a_2a_3a_4;u_1+u_2+u_3+u_4)\prod_{j=1}^4a_j^{u_j}}.
\end{multline*}
\end{theorem}

The identity is the equality of the superconformal indices of a 3d $\mathcal N=2$ $SU(2)$ theory with four doublets and of its confined description \cite{Gahramanov:2016wxi,Catak:2025fye}.

\begin{definition}[Trigonometric kernels]
Let $\Lambda=\mathbb{C}^\times\times\mathbb{Z}$ with $(s,p)\star(t,p')=(st,p+p')$, $\mathcal{A}=\{(t,p):|q|^{1/2}<|t|<1\}$, $X=\mathbb{T}\times\mathbb{Z}$, and
\begin{equation*}
K_{(t,p)}\bigl((x,m),(w,k)\bigr):=\frac{\Gamma_q(tx^{\pm1},p\pm m;w,k)}{t^{-2p}\,\Gamma_q(t^2;2p)},
\end{equation*}
with $\int_X F\,\mathrm{d}\mu:=\sum_{n\in\mathbb{Z}}\oint_{\mathbb{T}}F(z,n)\,\mathrm{d} z/\bigl(4\pi\mathrm{i}z\,\Gamma_q(1,0;z^2,2n)\bigr)$.
\end{definition}

The kernel is symmetric under $(x,m)\leftrightarrow(w,k)$, since its numerator equals the product of the four factors $\Gamma_q(tx^{\epsilon}w^{\delta};p+\epsilon m+\delta k)$, $\epsilon,\delta=\pm1$, divided by $t^{2p}x^{2m}w^{2k}$.

\begin{proposition}[Trigonometric decoration, cf.\ \cite{Catak:2025fye}]\label{prop:trigdec}
Let $(s,p),(t,p')\in\mathcal{A}$ with $|st|>|q|^{1/2}$. Then for all $(x,m),(w,k)\in X$
\begin{multline*}
\sum_{n\in\mathbb{Z}}\oint_{\mathbb{T}} K_{(s,p)}\bigl((x,m),(z,n)\bigr)\,K_{(t,p')}\bigl((z,n),(w,k)\bigr)\\
\times\frac{\mathrm{d} z}{4\pi\mathrm{i}z\,\Gamma_q(1,0;z^2,2n)}=K_{(st,p+p')}\bigl((x,m),(w,k)\bigr).
\end{multline*}
\end{proposition}
\begin{proof}
Apply Theorem~\ref{thm:trig} with $a=(sx,sx^{-1},tw,tw^{-1})$ and $u=(p+m,p-m,p'+k,p'-k)$. Then $|a_j|\in\{|s|,|t|\}$ and $|a_1a_2a_3a_4|=|st|^2>|q|$. \qed
\end{proof}

\begin{theorem}[Trigonometric chain]\label{thm:trigchain}
Let $N\ge2$ and $(t_j,p_j)\in\mathbb{C}^\times\times\mathbb{Z}$ with $|t_j|<1$ and $|t_1\cdots t_N|>|q|^{1/2}$. Put $T=t_1\cdots t_N$ and $P=p_1+\dots+p_N$. Then for $z_0,z_N\in\mathbb{T}$ and $n_0,n_N\in\mathbb{Z}$
\begin{multline}\label{eq:trigchain}
\sum_{n_1,\dots,n_{N-1}\in\mathbb{Z}}\oint_{\mathbb{T}^{N-1}}\prod_{j=1}^N\frac{\Gamma_q(t_jz_{j-1}^{\pm1},p_j\pm n_{j-1};z_j,n_j)}{t_j^{-2p_j}\,\Gamma_q(t_j^2;2p_j)}\\
\times\prod_{j=1}^{N-1}\frac{\mathrm{d} z_j}{4\pi\mathrm{i}z_j\,\Gamma_q(1,0;z_j^2,2n_j)}
=\frac{\Gamma_q(Tz_0^{\pm1},P\pm n_0;z_N,n_N)}{T^{-2P}\,\Gamma_q(T^2;2P)}.
\end{multline}
\end{theorem}
\begin{proof}
Since $|t_j|<1$, the moduli $|T_k|$ decrease in $k$, so all partial products lie in $\mathcal{A}$. Thus \eqref{eq:trigchain} is \eqref{eq:chain}, which follows from Proposition~\ref{prop:trigdec} and Theorem~\ref{thm:chain}. \qed
\end{proof}

Star-triangle and star-star relations at this level were obtained in \cite{Gahramanov:2015cva,Catak:2021coz}.

\subsection{The Limit $q\to1$}\label{sec:qlimit}

The complex gamma level is also reached from the trigonometric level. Unlike the limit $r\to\infty$, this route uses no asymptotic formula until the last step: by \eqref{eq:Gq} below, for every $q$ the trigonometric gamma function equals, up to the factor $(1-q)^{z-1}$, a $q$-deformation of the complex gamma function. These factors and the factors $a^nz^m$ cancel along a chain, so the trigonometric chains are $q$-deformations of the complex gamma chains, and only the final step $\Gamma^{\rm J}_q\to\Gamma$ is a limit.

Let $0<q<1$ with $q^{1/2}>0$, and let $\Gamma^{\rm J}_q(a)=(q;q)_\infty(1-q)^{1-a}/(q^a;q)_\infty$ be Jackson's $q$-gamma function, which tends to $\Gamma(a)$ as $q\to1^-$, locally uniformly away from the poles \cite{andrews_askey_roy_1999}. Put
\begin{equation*}
\boldsymbol{\Gamma}_q(z,y):=\frac{\Gamma^{\rm J}_q\bigl(\frac{z+y}{2}\bigr)}{\Gamma^{\rm J}_q\bigl(1-\frac{z-y}{2}\bigr)},\qquad W_q:=\mathrm{i}\Bigl[-\frac{2\pi}{|\log q|},\frac{2\pi}{|\log q|}\Bigr),
\end{equation*}
with the shorthands introduced for $\boldsymbol{\Gamma}$. Inserting the definition of $\Gamma^{\rm J}_q$ into the numerator $(q^{1+(y-z)/2};q)_\infty$ and the denominator $(q^{(y+z)/2};q)_\infty$ of $\Gamma_q(q^{z/2};y)$, the factors $(q;q)_\infty$ cancel and
\begin{equation}\label{eq:Gq}
\Gamma_q(q^{z/2};y)=(1-q)^{z-1}\,\boldsymbol{\Gamma}_q(z,y),\qquad z\in\mathbb{C},\ y\in\mathbb{Z}.
\end{equation}
The prefactor $(1-q)^{z-1}$ has the form of Lemma~\ref{lem:prefactor} with $C=1$, $L=(1-q)^{-1}$ and $\kappa=1$, the same form as in Proposition~\ref{prop:lensasym}.

Now let $L=(1-q)^{-1}$, $0<\operatorname{Re}\theta<1$, $p,m,k\in\mathbb{Z}$ and $x,w\in\mathrm{i}\mathbb{R}$. The numerator of the trigonometric kernel $K_{(q^{\theta/2},p)}$ is the product of four single factors divided by $q^{\theta p+mx+kw}$, and its denominator is $q^{-\theta p}\,\Gamma_q(q^\theta;2p)$. Applying \eqref{eq:Gq} to these five factors, and to the two factors of $\Gamma_q(1,0;z^2,2n)$ with $z=q^{x/2}$, gives
\begin{gather*}
L^{2\theta-3}q^{mx+kw}K_{(q^{\theta/2},p)}\bigl((q^{x/2},m),(q^{w/2},k)\bigr)=\frac{\boldsymbol{\Gamma}_q(\theta\pm x\pm w,p\pm m\pm k)}{\boldsymbol{\Gamma}_q(2\theta,2p)},\\
L^3q^{-2nx}\,\mathrm{d}\mu(z,n)=\frac{|\log q|}{1-q}\,\frac{\mathrm{d} x}{8\pi\mathrm{i}\,\boldsymbol{\Gamma}_q(\pm2x,\pm2n)},
\end{gather*}
where $x$ runs upwards through the window $W_q$; here $\mathrm{d} z/z=\frac12\log q\,\mathrm{d} x$, and the circle traversed counterclockwise corresponds to $W_q$ traversed downwards. The powers of $L$ and the factors $q^{mx}$ cancel in the decoration relation, since $L^3L^{2\theta-3}L^{2\theta'-3}=L^{2(\theta+\theta')-3}$.

Consequently, writing $t_j=q^{\theta_j/2}$ and $z_j=q^{x_j/2}$ in Theorem~\ref{thm:trigchain}, the conditions become $\operatorname{Re}\theta_j>0$ and $\operatorname{Re}(\theta_1+\dots+\theta_N)<1$, and \eqref{eq:trigchain} becomes \eqref{eq:complexchain} with $(t_j,z_j)$ replaced by $(\theta_j,x_j)$, $\boldsymbol{\Gamma}$ replaced by $\boldsymbol{\Gamma}_q$, each $\mathrm{d} x_j$ multiplied by $|\log q|/(1-q)$, and the integrals taken over $W_q$; the factors $q^{n_jx_j}$ cancel at the inner positions and agree at the endpoints. As $q\to1^-$, $\Gamma^{\rm J}_q\to\Gamma$, $|\log q|/(1-q)\to1$ and $W_q$ exhausts $\mathrm{i}\mathbb{R}$, so these $q$-complex chains degenerate termwise to the complex gamma chains of Theorem~\ref{thm:complexchain}.

The limit $q\to1$ of the index identity, in its six-parameter star-triangle form, was carried out in \cite{Eren:2019ibl}; Theorem~\ref{thm:complex} arises from Theorem~\ref{thm:trig} in the same way. Here the summation is bilateral from the outset, and only the continuous window grows. In the index, this limit shrinks the circle of $S^2\times S^1$. As for $r\to\infty$, the interchange of limit and sum/integral requires uniform bounds, which we do not discuss.

\section{Concluding Remarks}\label{sec:concl}
A four-parameter beta integral, read as a composition law $M(s)M(t)=M(s\star t)$, organizes hypergeometric integrals of several types into decoration Bailey chains. In the framework of Section~\ref{sec:framework} the composition law yields a Bailey step and a chain theorem.

The framework is realized at the hyperbolic (Theorem~\ref{thm:hypchain}), ordinary (Theorem~\ref{thm:ordchain}), lens hyperbolic (Theorem~\ref{thm:lenschain}), complex gamma (Theorem~\ref{thm:complexchain}) and trigonometric (Theorem~\ref{thm:trigchain}) levels. The complex gamma chains arise both from the lens chains as $r\to\infty$ (Proposition~\ref{prop:kernelconv}) and from the trigonometric chains as $q\to1$ (Section~\ref{sec:qlimit}). Two questions are left open: uniform bounds that justify the interchange of the limits with the sum/integrals, and the interpretation of the chains as quiver dualities.
\section*{Acknowledgments}
This article is based on a talk delivered at ATSF 2026 (Ankara, September \mbox{2-5}, 2026). The author is supported by the Scientific and Technological Research Council of T\"urkiye (T\"UB\.ITAK) under the 2224-B Domestic Scientific Events Participation Support Program 2026/2, grant number 1919B022605687. 
The author used Claude (Anthropic) for language improvement and for numerical checks of the identities. All content was reviewed and verified by the author, who takes full responsibility for the final version.
%
%

\end{document}